\documentclass[aps,prl,twocolumn,floatfix,longbibliography,a4paper,superscriptaddress]{revtex4-2}

\usepackage[modulo]{lineno}

\usepackage{amsmath, amssymb}
\usepackage{newtxtext,newtxmath}
\usepackage{graphicx}
\usepackage{xcolor}
\usepackage[hidelinks]{hyperref}
\usepackage[labelsep=space,labelfont={color=myColor,bf}]{caption}
\usepackage{braket}
\usepackage{booktabs}
\usepackage{ragged2e}

\definecolor{myColor}{rgb}{0.02,0.12,0.3}
\hypersetup{colorlinks=true, linkcolor=myColor, filecolor=myColor, urlcolor=myColor, citecolor=myColor, urlcolor=myColor}
\renewcommand{\thetable}{\arabic{table}}          

\makeatletter
\def\mr@key{methodsrefsplit}
\newif\ifmr@methods
\newcount\mr@nmain
\newcommand\methodsreferences{\if@filesw\immediate\write\@auxout{\string\citation{methodsrefsplit}}\fi}
\long\def\methodsrefsplit#1.{}
\AtBeginDocument{
  \let\mr@origbibitem\bibitem
  \def\bibitem{\@ifnextchar[\mr@origbibitem\mr@chk}}
\long\def\mr@skiprest#1\end{\end}
\long\def\mr@skipuntil#1\bibitem#2{
  \def\@tempa{#2}
  \ifx\@tempa\mr@key
    \expandafter\mr@startmethods
  \else
    \global\advance\mr@nmain\@ne
    \expandafter\mr@skipuntil
  \fi}
\def\mr@startmethods{\mr@methodsfalse\c@NAT@ctr=\mr@nmain\relax\ignorespaces}
\def\mr@chk#1{
  \def\@tempa{#1}
  \ifmr@methods
    \ifx\@tempa\mr@key
      \def\@tempb{\mr@startmethods}
    \else
      \global\mr@nmain\@ne
      \def\@tempb{\mr@skipuntil}
    \fi
  \else
    \ifx\@tempa\mr@key \def\@tempb{\mr@skiprest}
    \else \def\@tempb{\mr@origbibitem{#1}}\fi
  \fi
  \@tempb}
\newcommand\printmethodsreferences{
  \par
  \begingroup
    \mr@methodstrue\global\mr@nmain\z@
    \let\mr@savedlabel\label
    \def\label##1{\def\@tempa{##1}\def\@tempb{LastBibItem}
      \ifx\@tempa\@tempb\else\mr@savedlabel{##1}\fi}
    \let\auto@bib@innerbib\@empty
    \let\@FMN@list\relax
    \IfFileExists{\jobname.bbl}{\@input@{\jobname.bbl}}{}
  \endgroup
  \@ifundefined{auto@bib@empty}{}{\auto@bib@empty}}
\makeatother

\begin{document}
\addtolength{\hoffset}{-3.7mm}

\DeclareRobustCommand{\corr}{Corresponding authors:
  \href{mailto:pchristodoul@phys.ethz.ch}{pchristodoul@phys.ethz.ch},
  \href{mailto:donner@phys.ethz.ch}{donner@phys.ethz.ch}}

\title{Squeezed matter-wave diffraction from a correlated quantum grating}
\author{Panagiotis Christodoulou}
\thanks{\corr}
\author{Jacob F. Fricke}
\author{Nicolò Montalti}
\author{Nicola Reiter}
\author{Tobias Donner}
\thanks{\corr}
\author{Tilman Esslinger}
\affiliation{Institute for Quantum Electronics, ETH Zürich, 8093 Zürich, Switzerland}
\date{December 21, 2026}

\maketitle


\textbf{
Matter-wave diffraction exploits particles, from electrons to ultracold atoms~\cite{davisson1927a,davisson1927b,thomson1927a,thomson1927b,debroglie1925,estermann1930,mitchell1936,vonhalban1936,keith1988,arndt1999,kapitza1933,freimund2001,gould1986,ovchinnikov1999,kozuma1999,meng2023}, as quantum probes of spatial order. The probed structures, however, are typically described by classical potentials with fixed spatial profiles, from which particles scatter individually. Here we demonstrate diffraction from a quantum grating whose spatial profile remains undetermined throughout the process, with order instead encoded in quantum fluctuations. The underlying operator-valued potential has a vanishing mean and spatially periodic two-point correlations, giving rise to diffraction into pairs. We realize this grating by interfering the standing-wave vacuum mode of an optical cavity with a transverse running-wave coherent pump and probe it with a Bose--Einstein condensate. The cavity remains near vacuum without developing a coherent amplitude. The grating correlations, translationally symmetric along the pump direction but not along the cavity axis, are imprinted on the number-difference fluctuations of the diffracted atoms. We measure \(8.2^{+1.4}_{-1.0}\) dB of number squeezing (\(3.3^{+0.4}_{-0.4}\) dB without technical-noise subtraction) for ${\sim}800$ opposite-momentum pairs along the pump direction, while fluctuations along the cavity axis remain at the shot-noise level. Coherently seeding the cavity determines the spatial profile of the grating and drives a crossover from quantum pair diffraction to classical single-particle diffraction. We identify this crossover through changes in population-growth dynamics, number statistics and the progressive suppression of squeezing. Our results highlight diffraction as a probe of spatial quantum correlations and a source of squeezed matter waves for quantum-enhanced interferometry.
}

\begin{figure}[t]
  \centering
  \includegraphics[width=\columnwidth]{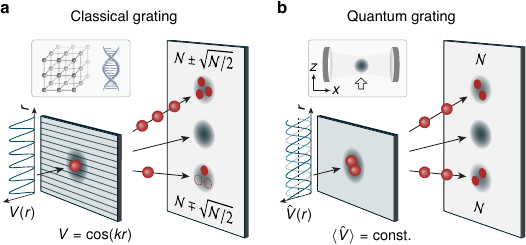}
\caption{\protect\justifying\textbf{Diffraction from classical and quantum gratings.}
\textbf{a,} 
A spatially modulated one-body potential $V(\mathbf r)$ 
gives rise to conventional single-particle diffraction to finite-momentum states, with shot-noise fluctuations in population differences, shown here for a fixed total of $2\mathcal{N}$ diffracted atoms.
\textbf{b,} 
An operator-valued potential $\hat V(\mathbf r)$ with spatially uniform mean but periodically correlated fluctuations can mediate pair diffraction, yielding suppressed population-difference fluctuations between modes of opposite momentum. Inset: Experimental realization of a quantum grating (vacuum lattice) through interference of the vacuum field of an optical cavity with a transverse coherent laser beam. The grating is probed by briefly pulsing it on a Bose–Einstein condensate at rest (sphere in inset).
}
\label{fig:1}
\end{figure}

Diffraction has long been a key probe of spatial order, revealing structures ranging from the periodic arrangement of atoms in crystals~\cite{friedrich1913,bragg1913} to the double helix of DNA~\cite{franklin1953}. Conventionally, the spatial order of the scattering medium is described by a classical one-body potential $V(\mathbf r)$, whose modulation breaks translational symmetry and whose Fourier components determine the momentum transfer to the incident wave (Fig.~\ref{fig:1}a). A uniform potential, preserving translational symmetry and containing only the zero-momentum Fourier component, does not induce diffraction.

This changes for a structure that must be described by an operator-valued quantum potential  $\hat V(\mathbf r)$~\cite{maschler2005}. Its quantum fluctuations may then drive pair-creation processes~\cite{walls2008}, enabling scattering even in the absence of a symmetry-breaking mean potential, i.e., with a spatially uniform quantum expectation value $\langle\hat V(\mathbf r)\rangle=\mathrm{const}$~(Fig.~\ref{fig:1}b). When these fluctuations exhibit periodic spatial correlations, they establish a distinct form of spatial order: a quantum diffraction grating. This order is encoded in the two-point covariance $C_V(\mathbf r_1,\mathbf r_2)$, whose Fourier components determine correlated momentum transfers to the center-of-mass and relative motion of the diffracted pair for a grating remaining in its initial state (Methods).

While the periodicity of a classical grating is directly revealed by the single-particle momentum distribution, the spatial order of a quantum grating 
is only encoded in two-particle momentum correlations. To extract this order from the momentum distribution, the correlations must be accessible through the fluctuations of population differences in distinguishable momentum modes. This is possible when the covariance is translationally symmetric, $C_V(\mathbf r_1,\mathbf r_2)=C_V(\mathbf r_1-\mathbf r_2)$, constraining the total momentum transfer to zero. For an incident wave with a narrow momentum distribution, such as our Bose--Einstein condensate, diffracted particles then emerge with opposite momenta, allowing their correlations to be detected through sub-shot-noise fluctuations in the population difference~\cite{jaskula2010,bucker2011}.

Classical diffraction gratings for ultracold gases employ periodic light shifts~\cite{grimm2000} generated by spatially modulated light intensity, with the optical fields either externally applied~\cite{kozuma1999,ovchinnikov1999} or through superradiant scattering~\cite{inouye1999,schneble2003}. To realize an optical quantum grating, we instead seek an intensity operator with spatially uniform mean but structured fluctuations. Quantum states of light, such as Fock and vacuum states, exhibit spatially correlated electric-field fluctuations with a vanishing mean, and effects of light quantization on single-particle diffraction have been theoretically explored~\cite{meystre1991,freyberger1999,meiser2005}. Yet achieving an analogous combination of uniform mean and structured fluctuations for the intensity operator is not straightforward. Indeed, for a single optical mode with spatial profile $g(\mathbf r)$, a uniform mean intensity ($\propto |g(\mathbf r)|^2$) necessarily implies a uniform intensity covariance ($\propto |g(\mathbf r_1)|^2|g(\mathbf r_2)|^2$) (Methods).

However, for two modes $g(\mathbf r)$ and $u(\mathbf r)$ with annihilation operators $\hat a$ and $\hat b$, the resulting intensity contains an interference term $\hat I \propto [\hat b^\dagger\hat a~ u^*(\mathbf r)g(\mathbf r)+\mathrm{H.c.}]$ in addition to the contributions of the individual modes. When interfering a quantum field with undefined phase ($\langle\hat a\rangle=0$) and a classical coherent field ($\langle\hat b\rangle=\beta$), the mean of the interference term vanishes ($\langle\hat b^\dagger\hat a\rangle = \beta^*\langle\hat a\rangle= 0$), while its fluctuations inherit those of the quantum field, amplified by the coherent amplitude ($\delta \hat I \propto \beta^* \hat a + \beta \hat a^\dagger$).

We realize such an optical quantum grating by interfering a coherent running-wave pump that propagates along $z$ with a cavity standing-wave mode along $x$ in its vacuum state (Fig.~\ref{fig:1}b), both with wavenumber $k$. This non-collinear geometry separates interference-driven diffraction peaks from those associated with the individual-mode intensities. The latter vanish when the cavity is kept in vacuum, together with the uniform intensity of the pump; the resulting operator-valued potential $\hat V(x,z)\propto\cos(kx)(\hat a e^{-ikz}+\hat a^\dagger e^{ikz})$ has a zero mean, $\langle\hat V\rangle=0$, and a covariance $C_V(\mathbf r_1,\mathbf r_2)\propto\cos(kx_1)\cos(kx_2)\cos[k(z_1-z_2)]$, with $\mathbf r_i=(x_i,z_i)$ (Methods). We refer to this realization of a quantum grating as an optical ‘vacuum lattice’.

\begin{figure}[t]
  \centering
  \includegraphics[width=1.0\columnwidth]{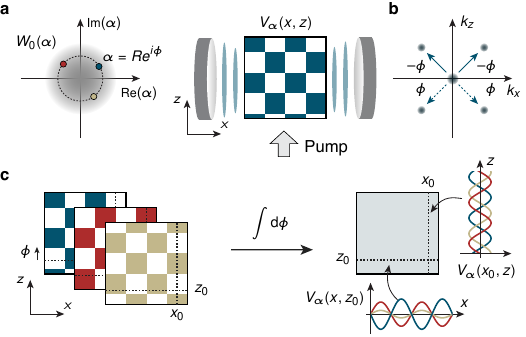}
 \caption{
\protect\justifying\textbf{Optical vacuum lattice.}
\textbf{a,} Left: Wigner representation of the cavity vacuum, $W_\mathrm{0}(\alpha)=2\pi^{-1}e^{-2|\alpha|^2}$. Right: Each phase-space point $\alpha=Re^{i\phi}$ corresponds, through interference with the coherent pump, to a checkerboard potential $V_\alpha(x,z)\propto R\cos(kx)\cos(kz-\phi)$, shifted by phase $\phi$ along $z$.
\textbf{b,} Diffraction from an individual checkerboard would couple a zero-momentum atom to four recoil modes, with opposite scattering phases $e^{\mp i\phi}$ for opposite momenta along $z$.
\textbf{c,} Different checkerboard potentials corresponding to different phase-space points, here chosen with the same amplitude $R$. Phase averaging removes the mean checkerboard pattern and the coherent single-particle scattering amplitudes, while preserving spatial correlations that allow pair diffraction. Along $z$, the translational symmetry of these correlations restricts pair diffraction to opposite momenta.}
\label{fig:2}
\end{figure}

The vacuum lattice can be visualized, using the Wigner function $W_\mathrm{0}(\alpha)$ of the cavity vacuum~\cite{schleich2001}, as checkerboard potentials spanning all phases along $z$ (Fig.~\ref{fig:2}). Each phase-space point $\alpha =Re^{i\phi}$ of the cavity with amplitude $R$ and phase $\phi$ corresponds, through interference with the pump, to a classical potential $V_\alpha(x,z)\propto R\cos(kx)\cos(kz-\phi)$ (Fig.~\ref{fig:2}a). This individual potential can be associated with the diffraction of a zero-momentum atom into a coherent superposition of the four recoil modes $(k_x,k_z)=(\pm k,\pm k)$ with scattering amplitudes $\propto Re^{\mp i\phi}$ for $k_z = \pm k$ (Fig.~\ref{fig:2}b). After quantum-mechanical averaging over the phase-isotropic $W_\mathrm{0}(\alpha)$, the checkerboard pattern disappears and the coherent single-particle scattering amplitudes are zero, reflecting the phase symmetry of the vacuum lattice (Fig.~\ref{fig:2}c). However, for two atoms scattered simultaneously into opposite momenta along $z$, the phase factors cancel, $e^{-i\phi}e^{i\phi}=1$, allowing pair-scattering amplitudes to add constructively and revealing how the vacuum lattice can support pair diffraction despite its vanishing mean potential.

To probe vacuum-lattice diffraction, we prepare a quasi-pure Bose--Einstein condensate of $N_{\text{BEC}}= 2.0(2)\times10^{4}$ $^{87}$Rb atoms, dispersively coupled to the vacuum field of a high-finesse optical cavity with field decay rate $\kappa=2\pi\times1.3$~MHz~\cite{ottl2006}. Following the pulsed-grating approach established for classical diffraction in ultracold gases~\cite{ovchinnikov1999,kozuma1999}, we apply the vacuum lattice to the atoms by pulsing the running-wave pump for a duration $t\leq 10~\mu$s at a power $P_\mathrm{ pump}$, inducing a homogeneous light shift of $V_\mathrm{p} = 460(40) E_{\mathrm{R}}$, where $E_\mathrm{ R}=\hbar\omega_\mathrm{ R}$ is the recoil energy at 780 nm. The pump frequency $\omega_\mathrm{p}$ is detuned from the atomic $D_2$ transition $\omega_\mathrm{a}$ by $\Delta_\mathrm{a}=\omega_\mathrm{p}-\omega_\mathrm{a} = -2\pi\times109$ GHz and from the cavity resonance $\omega_\mathrm{c}$ by $\Delta_\mathrm{c}=\omega_\mathrm{p}-\omega_\mathrm{c}-\Delta_\mathrm{N}=-2\pi\times160(2)\,\mathrm{MHz}$, where $\Delta_\mathrm{N}$ is the atom-induced cavity resonance shift (Methods). Dissipative superradiant scattering~\cite{inouye1999,schneble2003,kessler2014}, backaction-induced heating~\cite{murch2008} and self-organization~\cite{baumann2010} are suppressed by the large cavity detuning, which exceeds that of our previous experiment~\cite{finger2024} by an order of magnitude. Together with a pulse duration well below the recoil limit~\cite{cronin2009,gadway2009}, this places us in an unexplored coherent regime, where the quantum grating acts predominantly through operator-valued phase imprinting before appreciable atomic motion occurs. Throughout the pulse, the cavity stays close to the vacuum state, as detailed below.

\begin{figure*}[t]
   \centering
  \includegraphics[width=\textwidth]{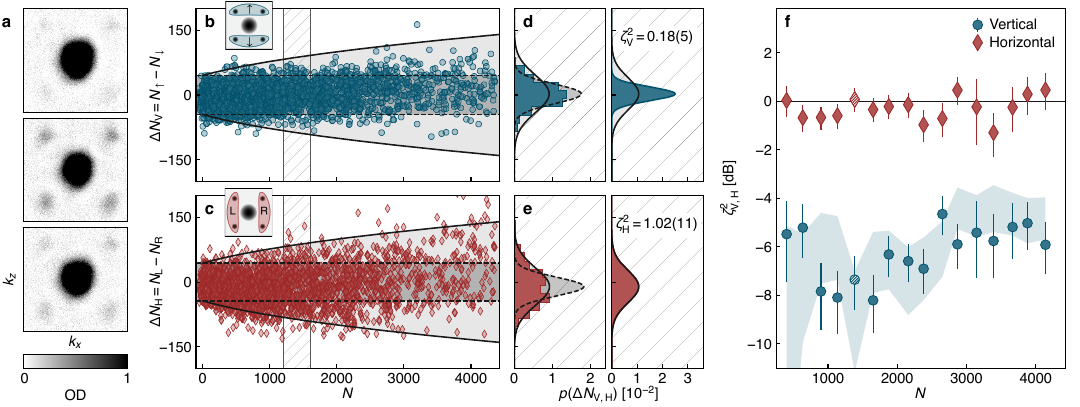}
\caption{\protect\justifying
\textbf{Probing vacuum-lattice correlations with a Bose–Einstein condensate.}
\textbf{a,} Representative time-of-flight absorption images showing four diffracted recoil modes $(k_x,k_z)=(\pm k,\pm k)$ after pulsing the vacuum lattice.
\textbf{b, c,} Shot-to-shot vertical and horizontal population differences, $\Delta N_\mathrm{V}=N_\uparrow-N_\downarrow$ and $\Delta N_\mathrm{H}=N_\mathrm{L}-N_\mathrm{R}$, versus total diffracted population $N$. Dashed lines indicate the $\pm2\sigma_\mathrm{V,H}$ bounds of independently calibrated technical noise; solid black lines show shot-noise expectations including this technical noise. 
\textbf{d, e,} Population-difference probability density distributions, $p(\Delta N_{\text{V,H}})$, within the window of $N$ striped in b,c. Left panels show measured distributions (blue and red), with dashed and solid black lines indicating technical-noise and shot-noise references (including technical noise), respectively. 
Right panels show Gaussian distributions obtained by subtracting the technical-noise variance from the measured variances (blue and red), alongside pure shot-noise references (black lines).
\textbf{f,} Number-squeezing parameter, $\zeta_\mathrm{V,H}^2$, after technical-noise subtraction. The striped data points correspond to the data from panels d and e. Error bars represent standard errors obtained by bootstrapping.  The blue shaded band shows the predicted deterioration of vertical squeezing due to secondary pair diffraction into higher-order momentum modes (Methods). 
Vertical squeezing reaches ${\sim}8.2$ dB, while horizontal fluctuations remain at shot noise, reflecting the translational symmetry of the vacuum-lattice covariance along the pump direction.
}
   \label{fig:3}
\end{figure*}

The momentum distribution is obtained by time-of-flight absorption imaging (Methods). Fig.~\ref{fig:3}a shows three experimental realizations for $t=8~\mu\mathrm{s}$ under identical conditions, exhibiting a diffraction-like momentum structure with strong shot-to-shot fluctuations in the total scattered atom number. The population of each recoil mode follows a broad thermal distribution, characteristic of vacuum-triggered parametric amplification~\cite{finger2024}.

To identify pair correlations, we determine the populations of the different peaks in over $2{,}600$ realizations of the experiment and analyze their fluctuations. We define the vertical population difference $\Delta N_\mathrm{V}=N_\uparrow-N_\downarrow$ between downstream- and upstream-scattered atoms along $z$, and the horizontal difference $\Delta N_\mathrm{H}=N_\mathrm{L}-N_\mathrm{R}$ between the atoms scattered to the left and to the right. Both $\Delta N_\mathrm{V}$ and $\Delta N_\mathrm{H}$ are plotted against the total diffracted population $N=N_\uparrow+N_\downarrow=N_\mathrm{L}+N_\mathrm{R}$ in Figs.~\ref{fig:3}b,c. Dashed lines indicate the $\pm 2\sigma_\mathrm{V,H}$ bounds, where $\sigma_\mathrm{V,H}$ is the technical-noise standard deviation, calibrated without diffracted atoms (Methods). Solid lines represent the shot-noise bounds including technical noise, $\pm 2(N+\sigma_\mathrm{V,H}^2)^{1/2}$. We restrict the analysis to $N\lesssim 4{,}300$, which encompasses ${\sim}96$\% of all realizations, as the high optical density of the scattered atoms makes atom-number extraction less reliable at larger populations (Methods).

The population differences exhibit a pronounced anisotropy. Along the pump direction (Fig.~\ref{fig:3}b), fluctuations in $\Delta N_\mathrm{V}$ remain below the shot-noise level across the full range of $N$. By contrast, those in $\Delta N_\mathrm{H}$ (Fig.~\ref{fig:3}c) are substantially larger. This anisotropy reflects the spatial structure of the vacuum-lattice covariance. Its translational symmetry along $z$, $C_V\propto\cos[k(z_1-z_2)]$, conserves the pair’s total momentum along this direction, enforcing opposite momentum transfers. On the other hand, the standing-wave structure along $x$, $C_V\propto\cos(kx_1)\cos(kx_2)$, permits both equal and opposite momentum transfers within a pair, obscuring the pairwise nature of diffraction.

To quantify this anisotropy, we select realizations with $1{,}200\leq N\leq 1{,}600$ (striped region in Figs.~\ref{fig:3}b,c), giving a mean diffracted population $N_\mathrm{0}=1{,}385(7)$. The distributions of $\Delta N_\mathrm{ V}$ and $\Delta N_\mathrm{ H}$ within this window (Figs.~\ref{fig:3}d,e, left panels) are compared with Gaussian shot-noise references of variance $N_\mathrm{0}+\sigma^2_\mathrm{ V,H}$ (solid lines) and technical-noise references of variance $\sigma_\mathrm{ V,H}^2$ (dashed lines). The horizontal distribution agrees with the shot-noise reference, whereas the vertical one approaches the technical-noise limit expected for perfectly correlated pairs. Within the selected window, we evaluate the number-squeezing parameter, $\xi^2_\mathrm{V,H}=\mathrm{Var}(\Delta N_{\text{V,H}})/N_\mathrm{0}$~\cite{vitagliano2014,qu2020}. Along the pump direction, we measure $\xi^2_\mathrm{ V}=0.56(5)$, directly demonstrating sub-shot-noise fluctuations. To isolate the atomic contribution to the measured distributions, we construct Gaussians using the measured variances corrected by subtracting \(\sigma_{\mathrm{V,H}}^2\), and plot them alongside pure shot-noise references of variance \(N_\mathrm{0}\) (Figs.~\ref{fig:3}d,e, right panels). The noise-corrected squeezing parameter, $\zeta^2_\mathrm{V,H}=[\mathrm{Var}(\Delta N_{\text{V,H}})-\sigma_\mathrm{V,H}^2]/N_\mathrm{0}$, gives $\zeta^2_\mathrm{ V}=0.18(5)$. Perpendicular to the pump, the fluctuations remain at shot noise, with $\zeta^2_\mathrm{ H}=1.02(11)$ (Methods).

\begin{figure*} [t]
  \centering
  \includegraphics[width=\textwidth]{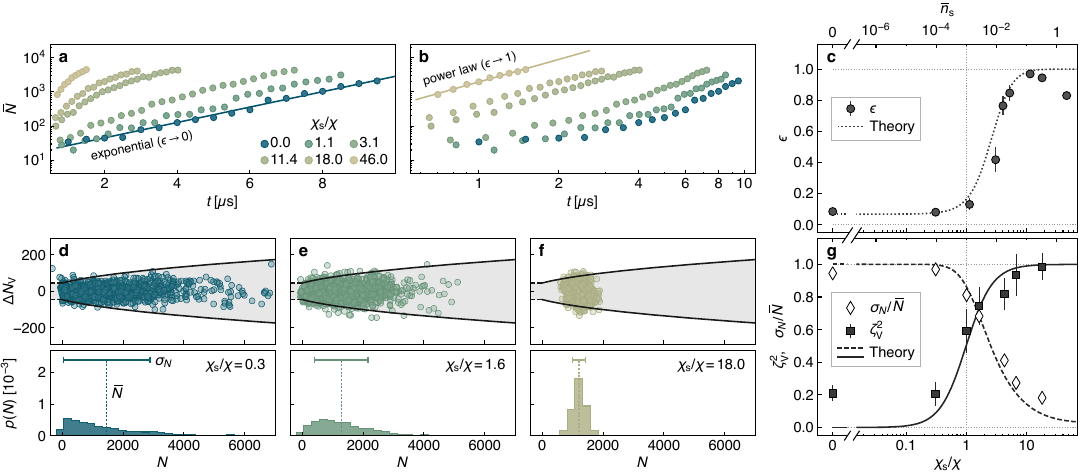}
\caption{\protect\justifying\textbf{Crossover from quantum pair diffraction to classical single-particle diffraction.}
\textbf{a,b,} Mean diffracted population versus pulse duration for different ratios $\chi_\mathrm{s}/\chi$ of the seed-induced single-particle diffraction coupling rate $\chi_\mathrm{s}$ and the pair-creation coupling rate $\chi$, on semi-logarithmic and double-logarithmic scales, respectively. The population growth evolves from exponential in the absence of seeding to quadratic for strong coherent seeding. Error bars represent the standard error of the mean and are smaller than the symbols.
\textbf{c,} Crossover from exponential to power-law growth versus $\chi_\mathrm{s}/\chi$ (lower axis) and corresponding mean intracavity seed occupation $\bar n_\mathrm{s}$ (upper axis), quantified by $\epsilon=\mathcal{X}_{\mathrm{exp}}^2/(\mathcal{X}_{\mathrm{pol}}^2+\mathcal{X}_{\mathrm{exp}}^2)$, where $\mathcal{X}_{\mathrm{pol}}^2$ and $\mathcal{X}_{\mathrm{exp}}^2$ are the chi-square values of the respective fits in \text{a,b}. The data are compared with our theoretical prediction, shown as dotted line (Methods).
\textbf{d--f,} Vertical population differences $\Delta N_\mathrm{V}$ versus the total diffracted population $N$ (top) and the corresponding $N$ distributions (bottom) for three seeding strengths with similar mean populations $\bar N$. 
\textbf{g,} Normalized total-population fluctuations $\sigma_{N}/\bar{N}$ (open diamonds), and squeezing parameter, $\zeta_\mathrm{V}^2$ (filled squares) versus $\chi_\mathrm{s}/\chi$ and $\bar n_\mathrm{s}$. The population statistics evolve from thermal, with relative fluctuations near unity, towards Poissonian, with relative fluctuations $1/\sqrt{\bar N}$, while squeezing progressively disappears. Lines show the corresponding theoretical predictions (Methods), and error bars indicate standard errors obtained by bootstrapping.
}
\label{fig:4}
\end{figure*} 

Fig.~\ref{fig:3}f shows $\zeta_\mathrm{V,H}^2$ as a function of $N$ while keeping the bin width fixed at 400 atoms. Vertical squeezing persists across the measured range, reaching its maximum of $\zeta_\mathrm{V}^2 = - 8.2^{+1.0}_{-1.4}$ dB (corresponding $\xi^2_\mathrm{V}=-3.3^{+0.4}_{-0.4}$ dB) for $N\approx 1{,}600$. At low $N$, detection noise limits our sensitivity to squeezing. At higher $N$, secondary pair diffraction from the already populated recoil modes redistributes correlations among momentum modes, reducing squeezing. We predict this reduction from the measured fluctuations of the weakly populated higher-order modes emerging at $N\approx 1{,}500$ (shaded band; Methods). The observed squeezing establishes the nonclassical character of the diffraction grating, distinguishing it from a classically fluctuating one~\cite{kim2022}.

We probe the role of the cavity field in the process by monitoring the photons leaking out of the cavity during the pump pulse~\cite{brennecke2013}. We infer an exponential growth of the mean intracavity photon occupation $\bar n$, mirroring the growth of the diffracted atomic population (Methods). At the end of the pump pulse, we extract $\bar n=0.06^{+0.04}_{-0.03}$ for $\bar N\approx 1{,}400$ diffracted atoms, while the time-averaged occupation over the pulse is $0.02^{+0.01}_{-0.01}$. Allowing for finite cavity occupation, our dispersive theory of coherent dynamics predicts a linear relation between the atomic and photonic populations, $\bar n_\mathrm{pred}\approx (2\omega_\mathrm{R}/|\Delta_\mathrm{c}|)\bar N$, which gives $\bar n_\mathrm{pred}\approx 0.07$ at 8~$\mu$s, in quantitative agreement with our measurement (Methods). The photon occupations are well below unity, indicating that substantial atomic pair populations develop while the cavity remains predominantly in its vacuum state.

Importantly, the coupled atom–cavity dynamics preserves the phase symmetry of the vacuum lattice, such that the coherent amplitudes of both the atomic recoil modes and the cavity field remain zero despite their growing populations (Methods). The vanishing cavity amplitude, \(\langle\hat a\rangle=0\), thus ensures a vanishing mean interference potential, \(\langle\hat V\rangle=0\), even at finite, dynamically generated cavity occupation, \(\langle\hat a^\dagger\hat a\rangle\neq0\).

We deliberately break this phase symmetry by injecting a coherent seed of variable power $P_{\mathrm{seed}}$ into the cavity mode along $x$ during the pump pulse, at the same optical frequency. In a similar spirit, coherent atomic seeding has previously been shown to restore classical mean-field dynamics in spinor condensates~\cite{evrard2021}. Here, the resulting nonzero cavity-field amplitude, $\langle\hat a\rangle\neq 0$, selects a definite spatial phase of the checkerboard potential and introduces coherent single-particle diffraction with a coupling rate $\chi_\mathrm{s}\propto\sqrt{P_\mathrm{ pump}P_\mathrm{ seed}}$ alongside pair diffraction with rate $\chi\propto P_\mathrm{pump}$ (Methods). Varying the seed power thus continuously tunes the relative contributions of the two processes. Although both populate the same momentum modes, they can be distinguished through their population dynamics and correlations.

We first investigate how this competition manifests itself in the population-growth dynamics. Figs.~\ref{fig:4}a,b show the mean diffracted population $\bar N$ versus pulse duration $t$, on semi-logarithmic and double–logarithmic scales, respectively, for different seed strengths. Without seeding, the population grows exponentially (Fig.~\ref{fig:4}a), characteristic of vacuum-triggered parametric amplification~\cite{klempt2010}. Strong seeding instead produces power-law growth, $\bar N \propto t^{\nu}$, with a mean exponent of \(\nu=2.17(2)\) across the three strongest seeds (Fig.~\ref{fig:4}b), close to the quadratic growth expected for classical diffraction~\cite{ovchinnikov1999,gadway2009}. We fit the dynamics to exponential and power-law functions and plot the relative fit quality, $\epsilon=\mathcal{X}_{\mathrm{exp}}^2/(\mathcal{X}_{\mathrm{pol}}^2+\mathcal{X}_{\mathrm{exp}}^2)$, against the relative seed strength $\chi_\mathrm{s}/\chi$ (Fig.~\ref{fig:4}c), where $\mathcal{X}_{\mathrm{exp}}^2$ and $\mathcal{X}_{\mathrm{pol}}^2$ are the corresponding chi-square values of the fits. As seeding increases, $\epsilon$ evolves from 0 to 1, revealing a continuous crossover from exponential to power-law growth.

We next examine the population statistics and correlations. Figs.~\ref{fig:4}d--f show $\Delta N_\mathrm{V}$ versus $N$ (top) and the corresponding $N$ distributions (bottom) for increasing $\chi_\mathrm{s}/\chi$, with comparable mean populations $\bar N$ achieved by adjusting the pulse duration (Methods). The distributions evolve from thermal towards Poissonian, with fluctuations $\sigma_{N}$ decreasing from $\bar N$ towards $\sqrt{\bar N}$ (Fig.~\ref{fig:4}g), closely following the crossover in population dynamics. In contrast, the $\Delta N_\mathrm{V}$ distribution broadens with increasing $\chi_\mathrm{s}/\chi$, indicating the loss of pair correlations. The squeezing parameter $\zeta_{\mathrm V}^2$, evaluated within $1{,}100\leq N\leq 1{,}500$ for all seeds, reveals that pair correlations degrade already for $\chi_{\mathrm s}/\chi<1$ (Fig.~\ref{fig:4}g), as reproduced by our theoretical model (Methods). Number squeezing thus provides an early signature of the crossover towards classical diffraction, preceding appreciable changes in population dynamics and statistics.

At fixed pump power, the relative seed strength $\chi_{\mathrm s}/\chi$ can equivalently be expressed in terms of the mean intracavity seed occupation $\bar n_{\mathrm s}\propto(\chi_{\mathrm s}/\chi)^2$ (upper axes in Figs.~\ref{fig:4}c,g). Remarkably, pair correlations degrade for seed occupations of $\bar n_\mathrm{s} \approx 10^{-3}$ photons, more than an order of magnitude below the measured time-averaged cavity occupation generated dynamically in the unseeded cavity. This pronounced sensitivity to coherent seeding supports the symmetry prediction of  $\langle\hat a\rangle=0$, and hence the persistence of the quantum grating. 

In conclusion, our results establish a regime of matter-wave optics in which spatial order is encoded in quantum correlations rather than in a classical mean potential. Conceptually, such a quantum grating is akin to a double-slit experiment in which the slit separation is well defined but the absolute slit positions remain quantum mechanically undetermined, with diffraction preserving the quantum state of the double slit. The realization of quantum diffraction offers a means to probe otherwise hidden spatial order in quantum systems, opening perspectives for exploring quantum optical lattices and superpositions of their associated many-body phases~\cite{maschler2005,caballero2015}. At the same time, quantum gratings can imprint their correlations onto the scattered particles, providing a source of squeezed matter waves for quantum-enhanced interferometry~\cite{lucke2011,linnemann2016}.


\bibliography{references}

\vspace{0.4cm}

\noindent\textbf{Acknowledgments} We thank Alexander Frank for assistance with the electronic equipment, and William D. Phillips, Helmut Ritsch, Monika Schleier-Smith and Florian Wepfer for fruitful discussions. 

\vspace{3mm}

\noindent\textbf{Funding} 
This research was supported by the Swiss National Science Foundation (SNSF) Projects No. 217124, No. 221538, and No. 223274, the Swiss State Secretariat for Education, Research and Innovation (SERI) under Grant No. MB22.00090, the SBFI Holograph UeMo19-5.1, the SNF IZ11Z0$\_$230870, and the SNF$\_$200020$\_$212168. The project is funded within the QuantERA II Programme, which has received funding from the EU’s Horizon 2020 research and innovation programme under Grant Agreement No. 101017733.
This work was supported by NCCR Precision, a National Centre of Competence in Research funded by the SNSF grant 51AU-0$\_$229299. 
We also acknowledge financing of this research within the framework of the second Swiss Contribution MAPS.\\    

\noindent\textbf{Author contributions}
P.~C., J.~F.~F., N.~M., and N.~R. prepared the experiment, P.~C., J.~F.~F., and N.~M. took and analyzed the data, N.~M. performed the numerical simulations, P.~C., T.~D., and T.~E. conceptualized the project, T.~D. and T.~E. supervised the work. All authors contributed to discussions and writing of the manuscript. 

\vspace{3mm}

\noindent\textbf{Competing interests} The authors declare no competing interests.

\vspace{3mm}

\noindent\textbf{Data availability} The data that support the findings of this study will be available in the ETH Zürich Research Collection. Any additional information is available from the corresponding authors on reasonable request.

\methodsreferences       

\setcounter{secnumdepth}{2}
\renewcommand{\thesubsection}{\Alph{subsection}}
\setcounter{equation}{0}
\setcounter{figure}{0}
\setcounter{table}{0}
\renewcommand{\theequation}{M\arabic{equation}}
\renewcommand{\thefigure}{M\arabic{figure}}
\renewcommand{\thetable}{M\arabic{table}}  

\vspace*{-0.3cm}
\section*{Methods}

\section{Theory}

\subsection{Diffraction from operator-valued potentials}
\label{sec:A}

\noindent \textbf{Correlated diffraction.}
In conventional diffraction, the grating is described by an external classical potential $V(\mathbf{r})$, whose spatial Fourier components determine the allowed momentum transfers in the first Born approximation~\cite{sakurai1994}. For a quantum grating, the potential becomes an operator $\hat{V}(\mathbf{r})$ acting on the quantum degrees of freedom of the grating, whose unperturbed eigenstates are denoted by $\ket{i}$,  $\ket{f}$, $\ket{m}$, etc. Its Fourier components, $\hat{V}_{\mathbf{q}}=\int d\mathbf{r}\,e^{-i\mathbf{q}\cdot\mathbf{r}}\hat{V}(\mathbf{r})$, induce transitions between grating states $\ket{i}$ and $\ket{f}$, with scattering amplitudes proportional to $\bra{f}\hat{V}_{\mathbf{q}}\ket{i}$, where $\hbar\mathbf{q}$ is the momentum transferred to the particle~\cite{cohen2024}. Thus, even a potential with vanishing mean, $\langle i|\hat V(\mathbf r)|i\rangle=0$, can induce single-particle scattering through transitions between different grating states~\cite{vanhove1954}.

However, for scattering processes that return the grating to its initial state, recovering the analogy with an external classical potential, first-order scattering probes only the mean potential and vanishes at finite momentum transfer for a spatially uniform mean. Second-order scattering can instead proceed through virtual grating excitations $\ket{m}$, with the two momentum transfers acting either on the same particle or on two distinct particles. For scattering from a Bose--Einstein condensate into initially empty recoil modes, the corresponding matrix elements scale as $\sqrt{N_\mathrm{BEC}}$ and $N_\mathrm{BEC}$, respectively, favouring two-particle diffraction. We therefore focus on two distinct particles receiving momentum transfers $\hbar\mathbf{q}_1$ and $\hbar\mathbf{q}_2$. 

We first consider a fixed temporal ordering, with the two transfers occurring at times $t_1$ and $t_2>t_1$, respectively. The corresponding scattering matrix element is $\mathcal{M}^{(2)}\propto \sum_{m\neq i}\bra{i}\hat{V}_{\mathbf{q}_2}\ket{m}\bra{m}\hat{V}_{\mathbf{q}_1}\ket{i}/(E_i-E_{m})$,  where $E_i$ and $E_m$ are the total unperturbed energies of the initial and intermediate particle--grating configurations, respectively. This perturbative description assumes weak coupling to the intermediate configurations. The energy difference in the denominator contains grating ($\Delta E_{\mathrm{g},m}$) and particle ($\Delta E_{\mathrm{p},m}$) contributions, i.e., $E_i-E_{m}=\Delta E_{\mathrm{g},m}+\Delta E_{\mathrm{p},m}$.  In the time domain, introducing the interaction-picture potential \(\hat V_{\mathbf q}(t)=e^{i\hat H_\mathrm{g}t/\hbar}\hat V_{\mathbf q}e^{-i\hat H_\mathrm{g}t/\hbar}\), with $\hat H_\mathrm{g}$ the unperturbed grating Hamiltonian, the scattering matrix element becomes \(\mathcal M^{(2)}\propto\int_{t_1}^{\infty}dt_2\sum_{m\neq i}\langle i|\hat V_{\mathbf q_2}(t_2)|m\rangle\langle m|\hat V_{\mathbf q_1}(t_1)|i\rangle \allowbreak e^{i\Delta E_{\mathrm{p},m}(t_2-t_1)/\hbar}\). Second-order scattering thus probes unequal-time potential correlations weighted by the intermediate particle evolution~\cite{lee1979}. 

A relevant regime arises when scattering proceeds through a single intermediate configuration or through multiple virtual pathways sharing the same energy denominator \(\Delta E\). The intermediate particle--grating evolution then contributes a common phase factor $e^{i\Delta E(t_2-t_1)/\hbar}$, such that integration over the relative interaction time gives a common prefactor, reducing to $\mathcal{M}^{(2)}\propto\Delta E^{-1}\sum_{m\neq i}\langle i|\hat V_{\mathbf q_2}(t_1)|m\rangle\langle m|\hat V_{\mathbf q_1}(t_1)|i\rangle$. Applying the completeness relation $\sum_{m\neq i}\ket{m}\bra{m}=\mathbb{I}-\ket{i}\bra{i}$ gives $\mathcal{M}^{(2)}\propto\langle i|\delta\hat V_{\mathbf q_2}(t_1)\delta\hat V_{\mathbf q_1}(t_1)|i\rangle/\Delta E$, where $\delta\hat V_{\mathbf q}(t)=\hat V_{\mathbf q}(t)-\langle i|\hat V_{\mathbf q}(t)|i\rangle$. For a stationary $\ket{i}$, the equal-time correlation is time independent and we omit its time argument. When grating energy differences also dominate over particle energy changes, \(|\Delta E_{\mathrm{g},m}|\gg|\Delta E_{\mathrm{p},m}|\), the common \(\Delta E\) gives an approximately momentum-independent denominator. The short intermediate timescale \(\hbar/|\Delta E|\) then allows the two transfers to be treated as one effectively instantaneous scattering event.

The total scattering amplitude for two particles receiving momentum transfers $\hbar\mathbf{q}_1$ and $\hbar\mathbf{q}_2$ is obtained by coherently summing both temporal orderings, although either contribution may vanish depending on the potential operator and the initial grating state. When both orderings share the same energy denominator, the resulting amplitude is proportional to $\bra{i}\delta\hat{V}_{\mathbf{q}_2}\delta\hat{V}_{\mathbf{q}_1}+\delta\hat{V}_{\mathbf{q}_1}\delta\hat{V}_{\mathbf{q}_2}\ket{i}/\Delta E\equiv\bra{i}\{\delta\hat{V}_{\mathbf{q}_1},\delta\hat{V}_{\mathbf{q}_2}\}\ket{i}/\Delta E$, with $\{\hat{A},\hat{B}\}=\hat{A}\hat{B}+\hat{B}\hat{A}$. For a momentum-independent denominator, the momentum dependence is thus determined by the momentum-space covariance $\tilde{C}_V(\mathbf{q}_1,\mathbf{q}_2)=\langle\{\delta\hat{V}_{\mathbf{q}_1},\delta\hat{V}_{\mathbf{q}_2}\}\rangle/2$, whose inverse Fourier transform defines the spatial covariance
\begin{equation}
    C_V(\mathbf{r}_1,\mathbf{r}_2)
    =\frac{1}{2}\langle\{\delta\hat{V}(\mathbf{r}_1),
    \delta\hat{V}(\mathbf{r}_2)\}\rangle,
    \label{eq:M_covariance}
\end{equation}
with $\delta\hat{V}(\mathbf{r})=\hat{V}(\mathbf{r})-\langle\hat{V}(\mathbf{r})\rangle$. The spatial covariance therefore predicts correlated momentum transfers in two-particle diffraction, analogous to the spatial potential in classical single-particle diffraction, without explicitly resolving the microscopic scattering pathways.

Correlated diffraction does not require particle indistinguishability. A Bose--Einstein condensate, however, maps momentum-transfer correlations directly onto final atomic momenta via its narrow momentum distribution and enhances pair diffraction and its detectability through bosonic stimulation.

In our experiment, the common-denominator condition is fulfilled for a cavity in vacuum, as only one intermediate grating state containing a single photon is accessible. The large cavity detuning places the system in the regime of effectively simultaneous pair diffraction (Sec.~\ref{sec:C}). At finite photon occupation, additional pathways involving photon annihilation introduce energy denominators of opposite sign, such that the scattering amplitude can no longer generally be inferred solely from the equal-time covariance. For our phase-symmetric cavity field, however, the covariance still determines the allowed transferred momenta in the dispersive limit (Sec.~\ref{sec:D}).

\vspace{3mm}

\noindent \textbf{Translational symmetry and momentum correlations.}
In two-particle diffraction governed by the spatial covariance, its symmetries determine the constraints on the momentum transfers within each pair. A translationally symmetric covariance depends only on the relative separation, $C_V(\mathbf{r}_1,\mathbf{r}_2)=C_V(\mathbf{r}_1-\mathbf{r}_2)$. Introducing the center-of-mass and relative coordinates $\mathbf{R}=(\mathbf{r}_1+\mathbf{r}_2)/2$ and $\mathbf{r}=\mathbf{r}_1-\mathbf{r}_2$, its Fourier transform becomes $\tilde{C}_V(\mathbf{q}_1,\mathbf{q}_2)=(2\pi)^d\delta(\mathbf{q}_1+\mathbf{q}_2)\tilde{C}_V((\mathbf{q}_1-\mathbf{q}_2)/2)$, where $d$ is the spatial dimension and $\tilde{C}_V(\mathbf{q})=\int d\mathbf{r}\,e^{-i\mathbf{q}\cdot\mathbf{r}}C_V(\mathbf{r})$. The delta function, reflecting the independence of the covariance from the center-of-mass coordinate $\mathbf R$, enforces $\mathbf q_1+\mathbf q_2=0$, selecting pairs of opposite momentum transfers, while periodic correlations in the relative coordinate $\mathbf r$ select discrete diffraction orders.
Our experiment simultaneously probes diffraction along the $z$ and $x$ directions, where translational symmetry of the covariance is preserved and broken, respectively.

\vspace{3mm}

\noindent \textbf{Limitations of single-mode optical gratings.}
A far-detuned quantized optical field gives rise to a dipole potential proportional to the normally ordered intensity operator, $\hat{V}(\mathbf{r})=\gamma_{\mathrm{dip}}\hat{E}^{(-)}(\mathbf{r})\hat{E}^{(+)}(\mathbf{r})$, where $\hat{E}^{(\pm)}(\mathbf{r})$ are the positive- and negative-frequency components of the electric-field operator and $\gamma_{\mathrm{dip}}$ is proportional to the real part of the scalar polarizability. Vacuum shifts beyond the rotating-wave approximation are neglected. For a single optical mode, $\hat{E}^{(+)}(\mathbf{r})=g(\mathbf{r})\hat{a}$, the potential becomes $\hat{V}(\mathbf{r})=\gamma_{\mathrm{dip}}|g(\mathbf{r})|^2\hat{n}$, where $g(\mathbf{r})$ is the spatial mode profile and $\hat{n}=\hat{a}^{\dagger}\hat{a}$ the photon-number operator. Its mean and covariance are
\begin{align}
\langle \hat{V}(\mathbf{r})\rangle
&=\gamma_{\mathrm{dip}}\langle\hat{n}\rangle
|g(\mathbf{r})|^2,\\
C_V(\mathbf{r}_1,\mathbf{r}_2)
&=\gamma_{\mathrm{dip}}^2
|g(\mathbf{r}_1)|^2|g(\mathbf{r}_2)|^2
\operatorname{Var}(\hat{n}).
\end{align}
Since $\hat{n}$ is non-negative, a vanishing mean potential implies a vanishing covariance. Indeed, despite their electric-field fluctuations, Fock states, including the vacuum, exhibit no dipole-potential fluctuations. A uniform nonzero mean likewise implies a uniform covariance, as both share the same mode-intensity profile. A single optical mode thus cannot realize a grating structured solely through potential fluctuations. 

\subsection{The atom–cavity framework}
\label{sec:B}

\noindent \textbf{Operator-valued optical potential.}
We consider a Bose--Einstein condensate of $N_{\mathrm{BEC}}$ atoms dispersively coupled to a standing-wave cavity mode along $x$ and driven by a coherent running-wave pump along $z$ (Fig.~1). Eliminating the electronically excited atomic state~\cite{ritsch2013} provides the dispersive light shift $\hat{V}_{\mathrm{disp}}(\mathbf{r})=\frac{\hbar}{\Delta_\mathrm{a}}[|u(\mathbf{r})|^2+g^2(\mathbf{r})\hat{a}^{\dagger}\hat{a}+u^*(\mathbf{r})g(\mathbf{r})\hat{a}+u(\mathbf{r})g(\mathbf{r})\hat{a}^{\dagger}]$, where $\Delta_\mathrm{a}$ is the pump--atom detuning, $u(\mathbf{r})=\Omega_\mathrm{p} e^{ikz}/\sqrt{2}$ is the pump coupling, with $\Omega_\mathrm{p}\propto\sqrt{P_{\mathrm{pump}}}$, and $g(\mathbf{r})=g_0\cos(kx)$ is the cavity coupling, with $g_0=2\pi\times12.6(2)$ MHz. The pump-induced light shift is spatially uniform, while the cavity-intensity term primarily shifts the cavity resonance and is negligible as a diffraction potential in the strong-pump, low-cavity-occupation regime. We therefore retain the pump--cavity interference potential
\begin{equation}
    \hat{V}(\mathbf{r})=V_0\cos(kx)
    \left(\frac{\hat{a}e^{-ikz}+\hat{a}^{\dagger}e^{ikz}}{\sqrt{2}}\right),
    \label{eq:M:potential}
\end{equation}
with $V_0\equiv 2\hbar\eta=\hbar\Omega_\mathrm{p} g_0/\Delta_\mathrm{a}\propto\sqrt{P_{\mathrm{pump}}}$. Introducing the cavity quadrature $\hat{X}_{\theta}=(\hat{a}e^{-i\theta}+\hat{a}^{\dagger}e^{i\theta})/\sqrt{2}$, we obtain $\hat{V}(x,z)=V_0\cos(kx)\hat{X}_{kz}$. As in optical homodyne detection~\cite{lvovsky2009}, the coherent pump acts as a local oscillator, here converting cavity-field fluctuations into potential fluctuations with a spatially varying quadrature angle \(\theta=kz\). The mean and covariance of the potential are determined by the quantum state of the cavity field.

\vspace{3mm}

\noindent \textbf{Many-body Hamiltonian.}
The coupled atom--cavity system is described by $\hat{H}=\hat{H}_{\mathrm{kin}}+\hat{H}_{\mathrm{cav}}+\hat{H}_{\mathrm{int}}$, where $\hat{H}_{\mathrm{kin}}=\int d\mathbf{r}\,\hat{\Psi}^{\dagger}(\mathbf{r})\frac{\hat{\mathbf{p}}^2}{2m}\hat{\Psi}(\mathbf{r})$ is the atomic kinetic energy, with $\hat{\Psi}(\mathbf{r})$ the atomic field operator and $m$ the atomic mass, and $\hat{H}_{\mathrm{cav}}=-\hbar\Delta_\mathrm{c}\hat{a}^{\dagger}\hat{a}$ is the cavity Hamiltonian in the pump rotating frame. The effective pump–cavity detuning \(\Delta_\mathrm{c}=\Delta_\mathrm{c}^{(0)}-\Delta_\mathrm{N}\) comprises the bare detuning \(\Delta_\mathrm{c}^{(0)}\) corrected for the atom-induced dispersive shift \(\Delta_\mathrm{N}=\mathcal{B}g_0^2N_{\rm BEC}/\Delta_\mathrm{a}\), with a spatial overlap factor \(\mathcal{B}=0.46(1)\) accounting for the finite condensate size and transverse cavity-mode profile. The interaction Hamiltonian is $\hat{H}_{\mathrm{int}}=\int d\mathbf{r}\,\hat{\rho}(\mathbf{r})\hat{V}(\mathbf{r})$, where $\hat{\rho}(\mathbf{r})=\hat{\Psi}^{\dagger}(\mathbf{r})\hat{\Psi}(\mathbf{r})$ is the atomic density operator. For the interference potential of Eq.~(\ref{eq:M:potential}), introducing the density-wave operator $\hat{\Theta}=\int d\mathbf{r}\,\hat{\rho}(\mathbf{r})\cos(kx)e^{ikz}$, we get
\begin{equation}
    \hat{H}_{\mathrm{int}}=\frac{V_0}{\sqrt{2}}
    \left(\hat{a}^{\dagger}\hat{\Theta}+\hat{a}\hat{\Theta}^{\dagger}\right).
    \label{eq:interaction_theta}
\end{equation}

\vspace{3mm}

\noindent \textbf{Collective recoil modes and three-mode Hamiltonian.}
Introducing the atomic density Fourier components $\hat{\rho}_{\mathbf{q}}=\int d\mathbf{r}\,\hat{\rho}(\mathbf{r})e^{i\mathbf{q}\cdot\mathbf{r}}=\sum_{\mathbf{k}'}\hat{c}^{\dagger}_{\mathbf{k}'+\mathbf{q}}\hat{c}_{\mathbf{k}'}$, where $\hat{c}_{\mathbf{k}'}$ annihilates an atom with momentum $\hbar\mathbf{k}'$, we obtain $\hat{\Theta}=[\hat{\rho}_{(k,k)}+\hat{\rho}_{(-k,k)}]/2$, with wave-vector components ordered as $(q_x,q_z)$. We adopt opposite Fourier-sign conventions for $\hat{V}_{\mathbf{q}}$ and $\hat{\rho}_{\mathbf{q}}$, such that both refer to a momentum transfer $+\hbar\mathbf{q}$ to the atom. For an initially zero-momentum condensate, the potential couples the condensate to four recoil modes with momenta $(p_x,p_z)=(\pm\hbar k,\pm\hbar k)$. The standing-wave cavity mode selects the symmetric combinations $\hat{c}_{\uparrow}=(\hat{c}_{(k,k)}+\hat{c}_{(-k,k)})/\sqrt{2}$ and $\hat{c}_{\downarrow}=(\hat{c}_{(k,-k)}+\hat{c}_{(-k,-k)})/\sqrt{2}$. Within the undepleted-condensate approximation, $\hat{c}_0\simeq\sqrt{N_{\mathrm{BEC}}}$, retaining terms linear in the recoil-mode operators gives
\begin{equation}
    \hat{\Theta}\simeq\sqrt{\frac{N_{\mathrm{BEC}}}{2}}
    \left(\hat{c}_{\uparrow}^{\dagger}+\hat{c}_{\downarrow}\right).
    \label{eq:theta_recoil}
\end{equation}
The resulting three-mode atom--cavity Hamiltonian becomes
\begin{equation}
\begin{aligned}
    \frac{\hat{H}_{\mathrm{3modes}}}{\hbar}
    ={}&-\Delta_\mathrm{c}\hat{a}^{\dagger}\hat{a}
    +\omega\left(\hat{c}_{\uparrow}^{\dagger}\hat{c}_{\uparrow}
    +\hat{c}_{\downarrow}^{\dagger}\hat{c}_{\downarrow}\right)\\
    &+\eta\sqrt{N_{\mathrm{BEC}}}
    \left[\hat{a}^{\dagger}
    \left(\hat{c}_{\uparrow}^{\dagger}+\hat{c}_{\downarrow}\right)
    +\mathrm{H.c.}\right],
\end{aligned}
\label{eq:three_mode_H}
\end{equation}
where $\omega=2\omega_{\mathrm{R}}$, with $\omega_{\mathrm{R}}=\hbar k^2/(2m)$ the single-photon recoil frequency. The interaction couples the cavity to the $\uparrow$ mode through atom--photon pair creation and to the $\downarrow$ mode through the exchange of an excitation between an atom and a photon.

\subsection{Diffraction from the vacuum lattice}
\label{sec:C}

\noindent \textbf{Mean and covariance of the vacuum lattice.}
For a cavity field in vacuum, $\langle\hat{a}\rangle=\langle\hat{a}^{\dagger}\rangle=0$, the interference potential of Eq.~(\ref{eq:M:potential}) has vanishing mean, $\langle\hat{V}(\mathbf{r})\rangle=0$. Using the vacuum quadrature anticommutator $\langle\{\hat{X}_{\theta_1},\hat{X}_{\theta_2}\}\rangle_{\mathrm{vac}}=\cos(\theta_1-\theta_2)$, its spatial covariance in Eq.~(\ref{eq:M_covariance}) becomes
\begin{equation}
    C_V(\mathbf{r}_1,\mathbf{r}_2)
    =\frac{V_0^2}{2}\cos(kx_1)\cos(kx_2)\cos[k(z_1-z_2)].
    \label{eq:vacuum_covariance}
\end{equation}
Following Sec.~\ref{sec:A}, the allowed momentum transfers are determined by the Fourier transform of the covariance,
\begin{equation}
\begin{aligned}
    \tilde{C}_V(\mathbf{q}_1,\mathbf{q}_2)
    \propto{}&\sum_{s_1,s_2=\pm1}
    \delta(q_{1x}-s_1k)\delta(q_{2x}-s_2k)\\
    &\times\sum_{s=\pm1}
    \delta(q_{1z}-sk)\delta(q_{2z}+sk).
\end{aligned}
\label{eq:vacuum_momentum_selection}
\end{equation}
The independent summation indices $s_1$ and $s_2$ allow independent momentum transfers $\pm\hbar k$ along the cavity axis $x$, whereas the common index $s$ enforces opposite momentum transfers along the pump direction $z$.

\vspace{3mm}

\noindent\textbf{Potential covariance as the effective interaction kernel.}
Projecting onto the cavity state \(|i_\mathrm{c}\rangle\), we obtain the effective atomic Hamiltonian \(\hat H_{\rm eff}\simeq\hat H_{\rm kin}+\hat H_{\rm eff}^{(1)}+\hat H_{\rm eff}^{(2)}\) to second order in \(\hat H_{\rm int}=\int d\mathbf r\,\hat\rho(\mathbf r)\hat V(\mathbf r)\), assuming \(\eta\sqrt{N_{\rm BEC}}/|\Delta_\mathrm{c}|\ll1\). The first-order term, \(\hat H_{\rm eff}^{(1)}=\langle i_\mathrm{c}|\hat H_{\rm int}|i_\mathrm{c}\rangle=\int d\mathbf r\,\hat\rho(\mathbf r)\langle i_\mathrm{c}|\hat V(\mathbf r)|i_\mathrm{c}\rangle\), describes single-particle diffraction from the mean potential and vanishes in vacuum. In the large-detuning limit, we adopt the common-denominator approximation (Sec.~\ref{sec:A}) and neglect cavity decay. Since \(\hat H_{\rm int}\) couples the vacuum exclusively to the one-photon state, we obtain \(\hat H_{\rm eff}^{(2)}=\langle 0_\mathrm{c}|\hat H_{\rm int}|1_\mathrm{c}\rangle\langle 1_\mathrm{c}|\hat H_{\rm int}|0_\mathrm{c}\rangle/(\hbar\Delta_\mathrm{c})=\langle 0_\mathrm{c}|\hat H_{\rm int}^2|0_\mathrm{c}\rangle/(\hbar\Delta_\mathrm{c})\). This term involves the potential correlation \(\langle 0_\mathrm{c}|\hat V(\mathbf r)\hat V(\mathbf r')|0_\mathrm{c}\rangle\), weighted by the product of atomic density operators. Since equal-time density operators commute, only the symmetric part of this correlation contributes. Together with the vanishing mean potential, this yields the vacuum-projected effective Hamiltonian, \(\hat H_{\rm vac}\equiv\hat H_{\rm eff}|_{i_\mathrm{c}=0_\mathrm{c}}\), with the spatial covariance as the interaction kernel,
\begin{equation}
    \hat{H}_{\mathrm{vac}}=\hat{H}_{\mathrm{kin}}
    +\frac{1}{\hbar\Delta_\mathrm{c}}
    \int d\mathbf{r}\,d\mathbf{r}'\,
    \hat{\rho}(\mathbf{r})C_V(\mathbf{r},\mathbf{r}')
    \hat{\rho}(\mathbf{r}').
    \label{eq:covariance_H}
\end{equation}

\vspace{3mm}

\noindent\textbf{Vacuum-projected two-mode Hamiltonian.}
The substitution of the vacuum covariance of Eq.~\eqref{eq:vacuum_covariance} into Eq.~\eqref{eq:covariance_H} gives $\hat{H}_{\mathrm{vac}}=\hat{H}_{\mathrm{kin}}+V_0^2\hat{\Theta}^{\dagger}\hat{\Theta}/(2\hbar\Delta_\mathrm{c})$, which, within the three-mode approximation of Eq.~(\ref{eq:theta_recoil}), becomes
\begin{equation}
\begin{aligned}
    \frac{\hat{H}_{\mathrm{2modes}}^{(\mathrm{vac})}}{\hbar}
    ={}&(\omega+\chi_{\mathrm{vac}})
    \left(\hat{c}_{\uparrow}^{\dagger}\hat{c}_{\uparrow}
    +\hat{c}_{\downarrow}^{\dagger}\hat{c}_{\downarrow}\right)\\
    &+\chi_{\mathrm{vac}}
    \left(\hat{c}_{\uparrow}^{\dagger}\hat{c}_{\downarrow}^{\dagger}
    +\hat{c}_{\uparrow}\hat{c}_{\downarrow}\right).
\end{aligned}
\label{eq:vacuum_pair_hamiltonian}
\end{equation}
Here, $\chi_{\mathrm{vac}}=N_{\mathrm{BEC}}\eta^2/\Delta_\mathrm{c}$. The diagonal interaction terms describe Bogoliubov-type collective recoil-energy shifts, while the off-diagonal terms describe pair creation and annihilation. The resulting two-mode squeezing Hamiltonian conserves the population difference $\hat{N}_{\uparrow}-\hat{N}_{\downarrow}$, with $\hat{N}_{\uparrow,\downarrow}=\hat{c}_{\uparrow,\downarrow}^{\dagger}\hat{c}_{\uparrow,\downarrow}$.

\subsection{Beyond the cavity vacuum}
\label{sec:D}

\noindent \textbf{Adiabatic elimination of the cavity field.}
To assess the validity of the vacuum-projected description, we retain the cavity as a dynamical mode with field-decay rate $\kappa$. The three-mode Hamiltonian of Eq.~\eqref{eq:three_mode_H} gives the cavity Heisenberg--Langevin equation $\dot{\hat{a}}=(i\Delta_\mathrm{c}-\kappa)\hat{a}-i\eta\sqrt{N_{\mathrm{BEC}}}(\hat{c}_{\uparrow}^{\dagger}+\hat{c}_{\downarrow})+\sqrt{2\kappa}\hat{a}_{\mathrm{in}}$, where $\hat{a}_{\mathrm{in}}$ is the vacuum input-field operator~\cite{gardiner1985}. For a fast cavity response, $\sqrt{\Delta_\mathrm{c}^2+\kappa^2}\gg\omega,\eta\sqrt{N_{\mathrm{BEC}}}$, we adiabatically eliminate the cavity field~\cite{reiter2012} by setting $\dot{\hat{a}}\simeq0$ to get
\begin{equation}
    \hat{a}\simeq
    \frac{\eta\sqrt{N_{\mathrm{BEC}}}}{\Delta_\mathrm{c}+i\kappa}
    (\hat{c}_{\uparrow}^{\dagger}+\hat{c}_{\downarrow})
    +\frac{i\sqrt{2\kappa}}{\Delta_\mathrm{c}+i\kappa}\hat{a}_{\mathrm{in}}.
    \label{eq:adiabatic_cavity}
\end{equation}
Substituting into the atomic equations of motion, we get $\dot{\hat{c}}_{\downarrow}=-i(\omega+\tilde{\chi})\hat{c}_{\downarrow}-i\tilde{\chi}\hat{c}_{\uparrow}^{\dagger}+\hat{h}$ and $\dot{\hat{c}}_{\uparrow}^{\dagger}=i(\omega+\tilde{\chi})\hat{c}_{\uparrow}^{\dagger}+i\tilde{\chi}\hat{c}_{\downarrow}-\hat{h}$, where $\tilde{\chi}=\chi-i\gamma$, with $\chi=N_{\mathrm{BEC}}\eta^2\Delta_\mathrm{c}/(\Delta_\mathrm{c}^2+\kappa^2)$ and $\gamma=N_{\mathrm{BEC}}\eta^2\kappa/(\Delta_\mathrm{c}^2+\kappa^2)$ the coherent and dissipative coupling strengths, respectively, and $\hat{h}=\eta\sqrt{2\kappa N_{\mathrm{BEC}}}\hat{a}_{\mathrm{in}}/(\Delta_\mathrm{c}+i\kappa)$ the noise operator. This noise originates from vacuum fluctuations entering the cavity that cause heating of atoms and, balanced against cavity-induced damping, drive a condensate towards a depleted steady state~\cite{szirmai2009}. Our experiment takes place on much shorter timescales, making this effect negligible. For initially unoccupied recoil modes and vacuum input, the mean populations are $\bar{N}_{\uparrow}=|\cosh\lambda t+i(\omega+\tilde{\chi})\sinh(\lambda t)/\lambda|^2-1$ and $\bar{N}_{\downarrow}=|\tilde{\chi}\sinh(\lambda t)/\lambda|^2$, with $\lambda^2=-\omega(\omega+2\tilde{\chi})$.

\vspace{3mm}

\noindent \textbf{Coherent and dissipative processes.}
To distinguish the underlying scattering mechanisms, we consider the short-time expansion ($|\lambda|t\ll1$) of the mean populations,
\begin{equation}
    \bar{N}_{\uparrow}\simeq\chi^2t^2+\gamma^2t^2+2\gamma t,
    \qquad
    \bar{N}_{\downarrow}\simeq\chi^2t^2+\gamma^2t^2.
   \label{eq:short_time_populations}
\end{equation}
The terms \(\chi^2t^2\) and \(\gamma^2t^2\) describe balanced populations arising from coherent and dissipative coupling, respectively, while \(2\gamma t\) accounts for unpaired scattering. At pump–cavity resonance (\(\chi=0\)), pair formation can be understood through two successive scattering events from the pump into the cavity and back into the pump, mediated by a real photon. An analogous mechanism occurs for a short pulse in free space superradiance~\cite{schneble2003}, where the optical continuum provides resonant scattering modes. For large cavity detuning (\(\gamma/|\chi|\ll1\)), coherent pair diffraction mediated by virtual photons, a single second-order diffraction process consistent with the covariance-based description of Sec.~\ref{sec:A}, dominates.

\vspace{3mm}

\noindent \textbf{Cavity-eliminated two-mode Hamiltonian.}
Neglecting dissipation in the far-detuned regime, we recover the form of the vacuum-projected Hamiltonian of Eq.~(\ref{eq:vacuum_pair_hamiltonian}), with $\chi_{\mathrm{vac}}$ replaced by $\chi$,
\begin{equation}
\begin{aligned}
    \frac{\hat{H}_{\mathrm{2modes}}^{(\mathrm{elim})}}{\hbar}
    ={}&(\omega+\chi)
    (\hat{c}_{\uparrow}^{\dagger}\hat{c}_{\uparrow}
    +\hat{c}_{\downarrow}^{\dagger}\hat{c}_{\downarrow})\\
    &+\chi(\hat{c}_{\uparrow}^{\dagger}\hat{c}_{\downarrow}^{\dagger}
    +\hat{c}_{\uparrow}\hat{c}_{\downarrow}).
\label{eq:eliminated_Hamiltonian}
\end{aligned}
\end{equation}
Unlike vacuum projection, adiabatic elimination allows for finite cavity occupation and photon leakage. For our experimental parameters, $\chi/\chi_{\mathrm{vac}}=\Delta_\mathrm{c}^2/(\Delta_\mathrm{c}^2+\kappa^2)\simeq0.99993$ and $\gamma/|\chi|=\kappa/|\Delta_\mathrm{c}|\simeq0.008$, indicating that the two descriptions predict nearly identical coherent atomic dynamics. Whether the cavity itself remains predominantly in vacuum requires an independent assessment of its photon occupation.

\vspace{3mm}

\noindent \textbf{Intracavity photon population.}
Evaluating $\bar{n}=\langle\hat{a}^{\dagger}\hat{a}\rangle$ using Eq.~(\ref{eq:adiabatic_cavity}) for vacuum input gives $\bar{n}\simeq N_{\mathrm{BEC}}\eta^2[1+\bar{N}_{\uparrow}+\bar{N}_{\downarrow}+2\mathrm{Re}\langle\hat{c}_{\uparrow}\hat{c}_{\downarrow}\rangle]/(\Delta_\mathrm{c}^2+\kappa^2)$. Neglecting dissipation and assuming constant pump strength and cavity detuning, energy conservation implies $\langle\hat{H}_{\mathrm{2modes}}^{(\mathrm{elim})}\rangle=0$ for initially unoccupied recoil modes, giving $(\omega+\chi)(\bar{N}_{\uparrow}+\bar{N}_{\downarrow})+2\chi\mathrm{Re}\langle\hat{c}_{\uparrow}\hat{c}_{\downarrow}\rangle=0$. Eliminating the anomalous correlation eventually yields, for red cavity detuning $\Delta_\mathrm{c}<0$,
\begin{equation}
    \bar{n}\simeq\frac{|\chi|}{|\Delta_\mathrm{c}|}
    +\frac{\omega}{|\Delta_\mathrm{c}|}
    (\bar{N}_{\uparrow}+\bar{N}_{\downarrow}).
    \label{eq:photons}
\end{equation}
The constant term reflects the pump-induced photonic admixture, while the population-dependent term arises from the finite recoil energy, which prevents complete cancellation between the population and anomalous-correlation contributions. For our experimental parameters, $|\chi|/|\Delta_\mathrm{c}|\simeq1.0\times10^{-3}$ and $\omega/|\Delta_\mathrm{c}|\simeq4.7\times10^{-5}$, such that even the diffraction of our ${\sim}1,400$ diffracted atoms must be accompanied by a mean intracavity occupation of only ${\sim}0.07$ photons.

\vspace{3mm}

\noindent \textbf{Quantum state of the atomic and cavity modes.}
The Hamiltonian of Eq.~(\ref{eq:three_mode_H}), the initial state and cavity loss respect the continuous phase symmetry \(\hat a\to e^{i\varphi}\hat a\), \(\hat c_\uparrow\to e^{-i\varphi}\hat c_\uparrow\) and \(\hat c_\downarrow\to e^{i\varphi}\hat c_\downarrow\). Consequently, all single-mode first and anomalous second moments vanish, including $\langle\hat{a}\rangle=\langle\hat{a}^2\rangle=0$, while intermode correlations such as \(\langle\hat c_\uparrow\hat c_\downarrow\rangle\) can remain nonzero. Since the dynamics preserve Gaussianity, each reduced mode is thermal, with \(\mathrm{Var}(n)=\bar n(1+\bar n)\) and \(\mathrm{Var}(\hat N_{\uparrow,\downarrow})=\bar N_{\uparrow,\downarrow}(1+\bar N_{\uparrow,\downarrow})\), consistent with Ref.~\cite{finger2024}. Despite the individual thermal statistics, the joint atom–cavity state can exhibit three-mode entanglement. Because of $\langle \hat a\rangle = 0$, the mean interference potential remains zero, while, using $\langle\{\hat{X}_{\theta_1},\hat{X}_{\theta_2}\}\rangle=(1+2\bar{n})\cos(\theta_1-\theta_2)$, the spatial covariance becomes
\begin{equation}
C_V^{(\mathrm{cav})}(\mathbf r_1,\mathbf r_2)
=(1+2\bar n)C_V(\mathbf r_1,\mathbf r_2).
\end{equation}
Finite cavity occupation thus enhances potential fluctuations without modifying their spatial structure. However, the opposite energy denominators for virtual photon creation and annihilation yield \((\bar n+1)/\Delta_\mathrm{c}+\bar n/(-\Delta_\mathrm{c})=1/\Delta_\mathrm{c}\). To leading dispersive order, the covariance therefore still determines the momentum-selection rules, but its magnitude no longer determines the coherent coupling strength.

\vspace{3mm}

\noindent \textbf{Cavity output field and photon flux.}
The intracavity and output fields are related by $\hat{a}_{\mathrm{out}}=\sqrt{2\kappa}\hat{a}-\hat{a}_{\mathrm{in}}$~\cite{gardiner1985}. For vacuum input, a vanishing intracavity mean field implies then $\langle\hat{a}_{\mathrm{out}}\rangle=0$, even for finite emitted photon flux, $\langle\hat{a}_{\mathrm{out}}^\dagger\hat{a}_{\mathrm{out}}\rangle=2\kappa\bar{n}$.

\subsection{Crossover from quantum to classical diffraction}
\label{sec:E}

\noindent\textbf{Effective Hamiltonian for seeded diffraction.}
To describe the interplay between quantum and classical diffraction, we decompose the cavity-field operator as $\hat{a}=\alpha_\mathrm{s}+\delta\hat{a}$, where $\alpha_\mathrm{s}=|\alpha_\mathrm{s}|e^{i\phi_\mathrm{s}}$ is the coherent amplitude imposed by the seed and $\delta\hat{a}$ describes the quantum fluctuations. The interference potential separates into $\hat{V}_{\mathrm{tot}}(\mathbf{r})=V_\mathrm{s}(\mathbf{r})+\delta\hat{V}(\mathbf{r})$, with the classical contribution $V_\mathrm{s}(x,z)=\sqrt{2}V_0|\alpha_\mathrm{s}|\cos(kx)\cos(kz-\phi_\mathrm{s})$ and the fluctuation contribution $\delta\hat{V}(\mathbf{r})$ obtained from Eq.~(\ref{eq:M:potential}) by substituting $\hat{a}\to\delta\hat{a}$. Replacing this decomposition into Eq.~(\ref{eq:three_mode_H}) and adiabatically eliminating $\delta\hat{a}$ as in Sec.~\ref{sec:D} provides the effective Hamiltonian
\begin{equation}
\begin{aligned}
    \frac{\hat{H}_{\mathrm{2modes}}^{(\mathrm{seed})}}{\hbar}
    ={}&(\omega+\chi)
    (\hat{c}_{\uparrow}^{\dagger}\hat{c}_{\uparrow}
    +\hat{c}_{\downarrow}^{\dagger}\hat{c}_{\downarrow})
    +\chi(\hat{c}_{\uparrow}^{\dagger}\hat{c}_{\downarrow}^{\dagger}
    +\hat{c}_{\uparrow}\hat{c}_{\downarrow})\\
    &+\chi_\mathrm{s}\left[e^{-i\phi_\mathrm{s}}
    (\hat{c}_{\uparrow}^{\dagger}+\hat{c}_{\downarrow})
    +\mathrm{H.c.}\right],
\end{aligned}
\label{eq:seeded_hamiltonian}
\end{equation}
where $\chi_\mathrm{s}=\eta\sqrt{N_{\mathrm{BEC}}}|\alpha_\mathrm{s}|$ is the collective coupling to the classical grating.

\vspace{3mm}

\noindent \textbf{Atomic dynamics under coherent seeding.}
The analytical solution of the Heisenberg equations of motion under Eq.~(\ref{eq:seeded_hamiltonian}) gives the mean total diffracted population $\bar{N}_{\mathrm{tot}}(t)=\bar{N}(t)+\bar{N}_\mathrm{s}(t)$. The fluctuation-induced contribution $\bar{N}(t)=2(\chi/\lambda)^2\sinh^2(\lambda t)$ is identical to that of unseeded pair diffraction. The seed-induced contribution is $\bar{N}_\mathrm{s}(t)=2\chi_\mathrm{s}^2[\sinh^2(\lambda t)/\lambda^2+(\omega^2/\lambda^4)(\cosh(\lambda t)-1)^2]$, whose short-time expansion is
\begin{equation}
    \bar{N}_\mathrm{s}(t)=2\chi_\mathrm{s}^2t^2
    \left[1-\frac{\omega^2}{12}t^2
    -\frac{2\omega\chi}{3}t^2+\mathcal{O}(t^4)\right].
    \label{eq:populations}
\end{equation}
The leading quadratic term $\bar{N}_\mathrm{s}^{(\mathrm{RN})}(t)=2\chi_\mathrm{s}^2t^2$ of Eq.~(\ref{eq:populations}) reproduces classical Raman--Nath diffraction~\cite{ovchinnikov1999}, with the characteristic Bessel-function dynamics recovered when accounting for condensate depletion and higher diffraction orders. The first fourth-order correction, $-\chi_\mathrm{s}^2\omega^2t^4/6$, describes the departure from the ideal Raman--Nath regime due to kinetic phase accumulation during the diffraction pulse. The second correction, $-4\omega\chi_\mathrm{s}^2\chi t^4/3$, captures the interplay between quantum and classical diffraction. Physically, classical diffraction coherently populates the same recoil modes into which quantum pair diffraction scatters atoms, thereby providing an atomic seed for parametric amplification.

\vspace{3mm}

\noindent \textbf{Population statistics and number squeezing.}
From the analytical solutions for $\hat{c}_\uparrow(t)$ and $\hat{c}_\downarrow(t)$ under the Hamiltonian of Eq.~(\ref{eq:seeded_hamiltonian}), we obtain the population variances
\begin{align}
&\operatorname{Var}(\hat{N}_{\mathrm{tot}})
=\bar{N}(\bar{N}+2)+\bar{N}_\mathrm{s}(\bar{N}+1)+\mathcal{C},
\label{eq:statistics}\\
&\operatorname{Var}(\hat{N}_\uparrow-\hat{N}_\downarrow)
=\bar{N}_\mathrm{s}(\bar{N}+1)-\mathcal{C},
\label{eq:statistics2}
\end{align}
where $\mathcal{C}=4\mathrm{Re}[\langle\hat{c}_{\uparrow}\rangle^*\langle\hat{c}_{\downarrow}\rangle^*\langle\delta\hat{c}_{\uparrow}\delta\hat{c}_{\downarrow}\rangle]$ captures the phase-sensitive interplay between coherent displacements and correlated quantum fluctuations, with $\delta\hat{c}_{\uparrow,\downarrow}=\hat{c}_{\uparrow,\downarrow}-\langle\hat{c}_{\uparrow,\downarrow}\rangle$. For the theoretical curves in Fig.~4g, we evaluate $\sqrt{\mathrm{Var}(\hat{N}_{\mathrm{tot}})}/\bar{N}_{\mathrm{tot}}$ and $\mathrm{Var}(\hat{N}_{\uparrow}-\hat{N}_{\downarrow})/\bar{N}_{\mathrm{tot}}$ at a fixed mean diffracted population by adjusting the pulse duration for each seed strength, calibrated as explained in Sec.~\ref{sec:calibrations}.

\section{Experimental methods}
\label{sec:II}

\subsection{Atom-number counting and extraction of number squeezing}

\noindent \textbf{Absorption imaging of the momentum distribution.}
We extract the momentum distribution by absorption imaging after 4.7\,ms of time-of-flight expansion, during which the quantization axis is adiabatically rotated from $z$ to $y$, with a final bias field of ${\sim}$1\,G. The atoms are repumped from $\ket{F=1,m_F=-1}$ to the $F=2$ manifold for 130\,$\mu$s. Imaging with $\sigma^-$-polarized light along $y$ optically pumps the atoms towards the $\ket{F=2,m_F=-2}\to\ket{F'=3,m_F'=-3}$ cycling transition of the $D_2$ line. Approximately 200 absorption--emission cycles per atom render the imaging signal insensitive to the initial Zeeman-state distribution at the percent level. The imaging intensity is $I\simeq1.4I_{\mathrm{sat}}$, with $I_{\mathrm{sat}}=1.669\,\mathrm{mW\,cm^{-2}}$~\cite{steck2025}.

\vspace{3mm}

\noindent \textbf{Atom-number calibration.}
We obtain the atom number by integrating the column density reconstructed using the saturation-corrected Beer--Lambert law~\cite{reinaudi2007} over the region of interest. The effective absorption cross-section is calibrated by requiring the inferred condensate atom number to be independent of the imaging intensity. We calibrate the absolute atom-number scale against an independent measurement of the cavity dispersive shift~\cite{brennecke2007}, accounting for the spatial overlap between the condensate and the cavity mode. Comparing both measurements over a broad range of atom numbers reveals a constant correction factor $f=1.74(5)$, which we apply to the reconstructed column densities. The resulting systematic uncertainty in number squeezing is 2.9\% (0.13\,dB), not included in the statistical error bars of Figs.~3 and 4.

\vspace{3mm}

\noindent \noindent \textbf{Subtraction of predictable imaging backgrounds.}
The measured recoil-mode populations contain technical contributions from imaging-light fluctuations and condensate-induced distortions of the probe beam. We characterize these using condensate-only calibration images acquired under otherwise identical imaging conditions. Multivariate linear regression predicts the background in each recoil region from local probe-light intensities, optical densities in surrounding atom-free regions, and the condensate atom number and Thomas--Fermi radii along $x$ and $z$. The regression accounts for approximately 80--85\% of the variance in the calibration data. We treat these backgrounds as additive technical contributions, assuming they are uncorrelated with intrinsic recoil-population fluctuations, and apply the independently calibrated regression coefficients unchanged to the experimental data. This procedure relies on the condensate dominating the momentum distribution. At larger diffracted populations, the recoil peaks can themselves distort the probe beam, introducing backgrounds not captured by the calibration. We therefore restrict the analysis in Fig.~3 to $N\lesssim4{,}300$ atoms.

\begin{figure}[t]
  \centering
  \includegraphics[width=\columnwidth]{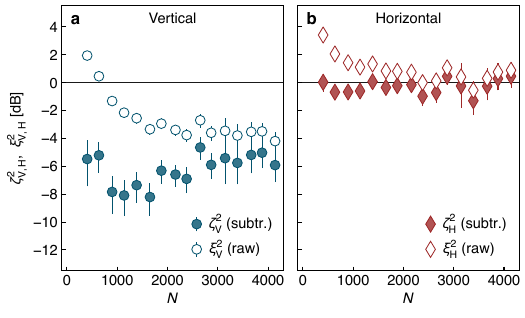}
\caption{
\protect\justifying{
    \textbf{Number-squeezing parameter with and without technical noise subtraction.}
\textbf{a,b}, Number-squeezing parameters for the vertical (\textbf{a}) and horizontal (\textbf{b}) population differences as a function of the first-order diffracted population $N$, without ($\xi_{\mathrm{V,H}}^2$, open symbols) and with ($\zeta_{\mathrm{V,H}}^2$, filled symbols) subtraction of the residual detection-noise variance. Vertical number squeezing is observed even without noise subtraction for populations above approximately 700 atoms, where the intrinsic squeezing becomes sufficient to overcome the independently calibrated detection noise of \(\sigma_\mathrm{V}=22.7(4)\) atoms.}
    }
\label{fig:m2}
\end{figure}

\vspace{3mm}

\noindent \textbf{Calibration of residual detection noise.}
To quantify the remaining detection noise that cannot be predicted on a shot-to-shot basis, we analyse the condensate-only calibration images after applying the same background correction as to the experimental data. The standard deviations of the vertical and horizontal population differences give $\sigma_{\mathrm{V}}=22.7(4)$ atoms and $\sigma_{\mathrm{H}}=21.9(5)$ atoms, respectively. These values agree with the fluctuations observed in the diffraction data in the limit of vanishing diffracted population. An independent estimate of the photon shot noise of the imaging light indicates that it dominates the residual detection noise.

\vspace{3mm}

\noindent \textbf{Extraction of number squeezing.}
We correct the measured population-difference variances for residual detection noise, yielding the number-squeezing parameter $\zeta_{\mathrm{V,H}}^2=[\mathrm{Var}(\Delta N_{\mathrm{V,H}})-\sigma_{\mathrm{V,H}}^2]/\bar{N}$. Sub-shot-noise fluctuations are also observed without this correction (Fig.~\ref{fig:m2}). The finite detection resolution, $\sigma_{\mathrm{V}}^2\simeq515$ atoms$^2$, prevents direct observation of vertical squeezing below approximately 515 atoms, even for perfectly correlated populations. Noise subtraction thus improves sensitivity at low atom numbers but is not required to establish the observable presence of squeezing.

\vspace{3mm}

\begin{figure}[t]
  \centering
  \includegraphics[width=\columnwidth]{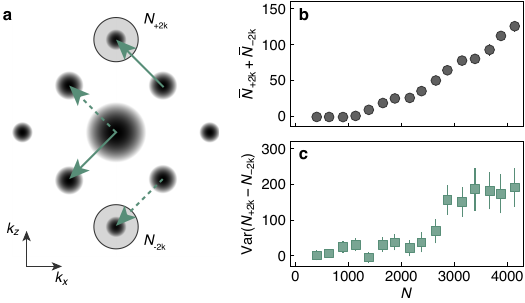}
\caption{\protect\justifying{\textbf{Secondary diffraction from first-order peaks.}
\textbf{a}, Additional pair-scattering channels opened by the population of the first-order recoil modes $(q_x,q_z)=(\pm k,\pm k)$. Solid and dashed arrow pairs indicate processes involving one condensate atom and one recoiling atom (asymmetric scattering), conserving total momentum along $z$.
\textbf{b}, Mean population of the higher-order modes $(k_x,k_z)=(0,\pm2k)$ versus the total first-order population $N$.
\textbf{c}, Variance of the higher-order population difference $N_{+2k}-N_{-2k}$, used to predict the squeezing deterioration in Fig.~3f. Error bars represent standard errors of the mean and bootstrapped standard errors of the variance in b and c, respectively.
 }
}
\label{fig:m3}
\end{figure}

\noindent \textbf{Higher-order population and squeezing deterioration.}
The vacuum-lattice covariance constrains momentum transfers rather than final atomic momenta. As recoil modes become populated, additional pair-scattering channels $\{q_1\to q_1+k,q_2\to q_2-k\}$ become accessible (Fig.~\ref{fig:m3}a), with $\hbar q_{1,2}$ denoting the atomic momentum components along $z$. Let $N_q$ be the total population with momentum component $\hbar q$ along $z$. The asymmetric processes $\{\pm k\to\pm2k,0\to\mp k\}$, indicated by the arrows in Fig.~\ref{fig:m3}a, change the first-order population difference $\Delta N_{\mathrm{V}}=N_{+k}-N_{-k}$ by $\mp2$. If these asymmetric processes dominate higher-order diffraction along $z$, the population difference becomes $\Delta N_{\mathrm{V}}=\Delta N_{\mathrm{V},0}-2(N_{+2k}-N_{-2k})$, with $\Delta N_{\mathrm{V},0}$ denoting the population difference in the absence of higher-order diffraction. In a simplified description, we neglect correlations between $\Delta N_{\mathrm{V},0}$ and $N_{+2k}-N_{-2k}$, obtaining
\begin{equation}
\zeta_{\mathrm{V}}^2\simeq\zeta_{\mathrm{V},0}^2+
    4\frac{\mathrm{Var}(N_{+2k}-N_{-2k})}{\bar{N}},
    \label{eq:higher_k}
\end{equation}
with $\zeta_{\mathrm{V},0}^2=\mathrm{Var}(\Delta N_{\mathrm{V},0})/\bar{N}$.
In contrast, symmetric scattering $\{+k\to+2k,-k\to-2k\}$ and scattering into modes with vanishing momentum along $z$ preserve the first-order population difference. Asymmetric scattering is expected to be favoured over the symmetric channels by the macroscopic condensate occupation and bosonic stimulation into populated first-order modes. The prediction in Fig.~3f uses Eq.~(\ref{eq:higher_k}) with the measured higher-order population-difference variance (Fig.~\ref{fig:m3}c) and the minimum measured squeezing parameter as $\zeta_{\mathrm{V},0}^2$. The agreement with the measurements supports asymmetric scattering as the dominant channel populating $N_{\pm2k}$, suggesting a redistribution rather than a loss of pair correlations.

\subsection{Calibration and measurement protocols}
\label{sec:calibrations}

\noindent \textbf{Pump and seed power calibrations.}
We calibrate the pump and seed field strengths using Kapitza--Dirac diffraction of a condensate from one-dimensional optical lattices~\cite{gadway2009}. For the pump calibration, we reduce the running-wave power to a fraction $\beta_\mathrm{p}=4.4(4)\times10^{-3}$ and retroreflect the beam, forming a lattice of depth $4\beta_\mathrm{p} V_\mathrm{p}$, with $V_\mathrm{p}=\hbar\Omega_\mathrm{p}^2/(2|\Delta_\mathrm{a}|)$ the full-power running-wave light shift. Fitting the Kapitza--Dirac oscillations in the applied time gives $4\beta_\mathrm{p} V_\mathrm{p}=8.08(13)E_{\mathrm{R}}$, and thus $V_\mathrm{p}=460(40)E_{\mathrm{R}}$. From this, we extract the coupling strength $|\eta|=\Omega_\mathrm{p}g_0/(2|\Delta_\mathrm{a}|)=2\pi\times35.6(16)$\,kHz. As a validation test, an independent fit to the unseeded population dynamics in Fig.~4a gives $|\eta|=2\pi\times38.3(20)$\,kHz, in close agreement. For the seed calibration, we apply 39.6 times the maximum seed power used in Fig.~4g (and Table~\ref{tab:selected_populations}) at the same cavity detuning, obtaining a cavity lattice depth $V_\mathrm{c}=4.94(11)E_{\mathrm{R}}$ and hence a mean intracavity photon occupation $\bar n_\mathrm{s}=|\Delta_\mathrm{a}|V_\mathrm{c}/(\hbar g_0^2)=12.8(5)$. Photon occupations at other seed powers are obtained by rescaling according to the photodiode signal monitoring the incident seed power.

\vspace{3mm}

\noindent \textbf{SPCM detection efficiency.}
We infer the intracavity photon population from photons leaking through one cavity mirror and detected by a single-photon counting module (SPCM). Driving the cavity with seed light, we measure a mean intracavity occupation of \(\bar n_\mathrm{s}=25.0(22)\) using the Kapitza–Dirac calibration described above. At the same seed power, the SPCM records a count rate of \(r=603(3)\times10^3\) counts/s. From \(r=2\epsilon_{\rm eff}\kappa\bar n\), with \(\kappa=2\pi\times1.3\) MHz, we obtain an effective detection efficiency of \(\epsilon_{\rm eff}=1.48(14)\times10^{-3}\), accounting for mirror outcoupling, optical losses and SPCM quantum efficiency.

\vspace{3mm}

\noindent \textbf{Selection of pump durations for different seed strengths.}
For Fig.~4d--f, we adjust the pump duration for each seed strength to obtain comparable mean diffracted populations (Table~\ref{tab:selected_populations}). Deviations from the time-evolution measurements of Figs.~4a,b at the same pulse durations may arise from slow drifts in $N_\text{BEC}$. Within the undepleted-condensate regime, $\sigma_N/\bar N$ and $\zeta_\text{V}^2$  are expected to be largely insensitive to these variations at a given relative seed strength. To compare squeezing across seed strengths (Fig.~4g), we select a common population window of \(1{,}100\leq N\leq1{,}500\), centered near the average population in Table~\ref{tab:selected_populations}.

\begin{table}[t]
    \centering
    \small
    \setlength{\tabcolsep}{10pt}
    \renewcommand{\arraystretch}{1.05}
    \begin{tabular}{rcl}
        \toprule
        $\chi_\mathrm{s}/\chi$ 
        & $t$ ($\mu$s) 
        & $\bar N $  
        \\
        \midrule
        0     & 8.0  & $1{,}406(26)$ \\
        0.31  & 8.2  & $1{,}469(42)$ \\
        1.01  & 6.9  & $1{,}012(28)$ \\
        1.63  & 6.5  & $1{,}286(25)$ \\
        4.28  & 4.3  & $1{,}412(18)$ \\
        6.68  & 3.5  & $1{,}335(15)$ \\
        18.0 & 1.6  & $1{,}209(8)$  \\
        \bottomrule
    \end{tabular}
    \caption{\protect\justifying{\textbf{Experimental parameters for Fig.~4d-g.}
    Selected pump durations $t$ and corresponding mean total populations $\bar N$ of the four diffracted modes  for different relative seed strengths $\chi_\mathrm{s}/\chi$. Uncertainties denote the standard error of the mean.} 
    }
    \label{tab:selected_populations}
\end{table}

\subsection{Analysis of atomic and photonic dynamics}

\noindent \textbf{Extraction of the growth-law parameter $\epsilon$.}
We restrict the fitting interval to times preceding the onset of higher-order diffraction, which occurs at different first-order populations for single-particle and pair diffraction, reflecting their different secondary scattering dynamics. For each seed strength, we fit the population dynamics to an exponential, \(N(t)=Ae^{\Gamma t}\), and a power law, \(N(t)=At^\nu\), extracting \(\epsilon\) from their chi-square values. For the theoretical prediction, we apply the same fitting procedure and intervals to the analytical dynamics of Sec.~\ref{sec:E}.

\vspace{3mm}
\begin{figure}[t]
  \centering
  \includegraphics[width=\columnwidth]{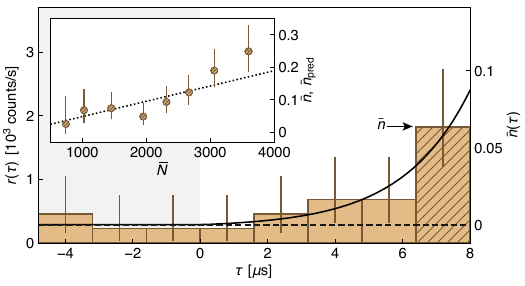}
\caption{\protect\justifying{
    \textbf{Intracavity photon occupation during pair diffraction.}
    Photon count rate $r$ (left axis) and corresponding mean intracavity photon occupation $\bar{n}(\tau)$ (right axis) versus the elapsed time $\tau$. The pump is applied for $t=8$\,$\mu$s starting at $\tau=0$; the grey region precedes the pulse. The dashed line denotes the measured background count rate and the solid line an exponential fit on the data. Error bars indicate 68\% Poisson intervals, asymmetric owing to the low photon counts. Inset: mean photon occupation $\bar{n}$ in the last striped time bin (data points) and the predicted occupation $\bar n_\text{pred}$ from Eq.~(\ref{eq:photons}) at $\tau=8~\mu$s (dotted line) versus the final mean diffracted population $\bar{N}$.}
    }
\label{fig:m4}
\end{figure}
\noindent \textbf{Extraction of the intracavity photon number.}
Photon arrival times are recorded with an SPCM during pair diffraction. Low photon counts due to the large cavity detuning and the limited detection efficiency \(\epsilon_{\rm eff}\) require bins of width \(\Delta\tau=1.6\,\mu\mathrm{s}\). From the detected photon rate \(r(\tau)=C(\tau)/(N_{\mathrm{rep}}\Delta\tau)\), where \(\tau\) denotes the elapsed time within the pump pulse and \(C(\tau)\) the total counts per bin over the \(N_{\mathrm{rep}}\) repetitions, we obtain the bin-averaged intracavity photon occupation \(\bar n(\tau)=\left[r(\tau)-r_\text{bg}\right]/(2\epsilon_{\mathrm{eff}}\kappa)\) (Fig.~\ref{fig:m4}). Here, $r_\text{bg}$ is the mean background count rate during the 1 ms preceding the pulse. The increase in photon occupation towards the end of the pulse is consistent with the expected exponential growth of the atomic and photonic populations. The occupation in the final time bin, \(\bar n=0.06^{+0.04}_{-0.03}\), is compatible with the predicted end-of-pulse value of \(0.07\) from Eq.~(\ref{eq:photons}). Post-selection on the diffracted population shows agreement with the predicted linear dependence of \(\bar n\) on \(\bar N\) (Fig.~\ref{fig:m4}, inset).

\printmethodsreferences
\end{document}